\documentclass[pdflatex,sn-nature]{sn-jnl}%
\usepackage{graphicx}%
\usepackage{multirow}%
\usepackage{amsmath,amssymb,amsfonts}%
\usepackage{amsthm}%
\usepackage[title]{appendix}%
\usepackage{xcolor}%
\usepackage{textcomp}%
\usepackage{manyfoot}%
\usepackage{booktabs}%
\usepackage{algorithm}%
\usepackage{algorithmicx}%
\usepackage{algpseudocode}%
\usepackage{listings}%
\theoremstyle{thmstyleone}%
\theoremstyle{thmstyletwo}%
\theoremstyle{thmstylethree}%

\unnumbered 
\begin{document}

\title[Article Title]{Robust orbital angular momentum-multiplexed diffractive inference under partial coherence}

\author[1]{\fnm{Yun} \sur{Liu}}
\author[1]{\fnm{Xinlei} \sur{Zhu}}
\author[1]{\fnm{Shuqin} \sur{Lin}}
\author[1]{\fnm{Jidong} \sur{Wu}}
\author[1]{\fnm{Xiaofeng} \sur{Peng}}
\author*[1]{\fnm{Yangjian} \sur{Cai}}\email{yangjiancai@sdnu.edu.cn}
\author*[2,3]{\fnm{Yijie} \sur{Shen}}\email{yijie.shen@ntu.edu.sg}
\author*[1]{\fnm{Jiayi} \sur{Yu}}\email{jiayiyu0528@163.com}

\affil[1]{\orgdiv{Shandong Provincial Key Laboratory of Light Field Manipulation Physics and Applications \& School of Physics and Optoelectronics}, \orgname{Shandong Normal University}, \orgaddress{\city{Jinan}, \postcode{250014}, \country{China}}}
\affil[2]{\orgdiv{Centre for Disruptive Photonic Technologies, School of Physical and Mathematical Sciences and The Photonics Institute}, \orgname{Nanyang Technological University}, \orgaddress{\city{Singapore}, \postcode{637371}, \country{Singapore}}}
\affil[3]{\orgdiv{School of Electrical and Electronic Engineering}, \orgname{Nanyang Technological University}, \orgaddress{\city{Singapore}, \postcode{639798}, \country{Singapore}}}

\abstract{Diffractive optical neural networks process information through optical propagation and spatial modulation, with multiplexed architectures enabling parallel inference across multiple tasks. However, networks trained under coherent illumination rely on interference relationships that can change with illumination coherence. Here we propose and experimentally demonstrate a partially coherent orbital angular momentum-multiplexed diffractive neural network trained on ensembles of random optical fields. This approach incorporates input-field statistics into the joint optimization of two shared phase-only diffractive layers and uses ensemble-averaged output intensity for classification. In numerical evaluations of nine tasks comprising 36 classes, changing the test illumination from fully coherent to a coherence length of 0.1 mm reduces overall accuracy by only 0.21 percentage points for a network trained at 0.1 mm, compared with 44.21 percentage points for coherent training. Accuracy changes remain within 2 percentage points for every task. Numerical and experimental detector readouts and classification margins support this stability, while interlayer-field analysis links preserved intensity representations to reduced classification degradation. For three-task parallel inference, the accuracy range across fully coherent to 0.05 mm test conditions decreases from 32.75 to 6.25 percentage points. Incorporating spatial-coherence statistics into shared-layer optimization thus improves tolerance to illumination changes while retaining task multiplexing.}

\maketitle

\section{Introduction}
Optical propagation, interference and spatial modes provide physical resources for parallel information processing\cite{1,2,3}. Diffractive optical neural networks optimize spatial modulation layers to map input fields onto task-dependent output intensity distributions, performing information transformations and classification through optical propagation\cite{4}. Fourier-space architectures, visible-wavelength implementations and detector-readout strategies have expanded their design space\cite{5,6,7}, while wavelength, polarization and metasurface architectures have enabled multichannel processing and task switching\cite{8,9,10,11,12}. Orbital angular momentum (OAM) offers an additional degree of freedom for task encoding, building on advances in vortex-field processing, mode multiplexing and OAM-encoded recognition\cite{13,14,15,16}. Different topological charges can label distinct recognition tasks, which shared diffractive layers map onto designated detector regions\cite{17}. This approach increases the number of tasks supported by a single network, but raises a fundamental practical question: can the shared network sustain reliable multitask inference when illumination statistics depart from those used in training?

Spatial coherence determines the statistical interference relationships between fields at different positions and can therefore alter the output intensity and classification performance of a diffractive network\cite{18,19}. For a network trained with deterministic coherent fields, the optimized phase profiles are closely tied to the interference established under the training illumination. Changing spatial coherence can modify interlayer intensity evolution and redistribute energy among detector regions even when the input image and task encoding remain unchanged, weakening the correct-class signal. High accuracy under one illumination condition consequently does not establish tolerance to changing illumination. In an OAM-multiplexed network, the same phase parameters must support several task-dependent optical mappings, making a systematic assessment of coherence mismatch particularly important.

A partially coherent field can be represented by an ensemble of random realizations with prescribed statistics, with its mean intensity obtained by averaging the individual intensities\cite{20}. Control and synthesis of spatial correlations provide further tools for optical-field design\cite{21,22}, and coherence tuning can modify interference artefacts in holographic systems\cite{23}. Previous work has investigated diffractive classification under partially coherent illumination, spatially incoherent intensity transformations and coherence-aware network optimization\cite{19,24,25}. An outstanding question is whether statistical-field optimization can be combined with OAM task multiplexing so that one set of diffractive layers sustains multitask recognition across different test coherence conditions. Connecting internal field evolution to the final classification output is also necessary to understand how this stability manifests physically.

Here we introduce a partially coherent OAM-multiplexed diffractive neural network (PC-OAM-MDNN) trained using ensembles of random optical fields. Different tasks and their random field realizations jointly constrain the shared phase parameters. We evaluate nine tasks comprising 36 classes across combinations of training and test coherence lengths, and examine classification stability through detector-plane intensities, confusion matrices, classification margins and interlayer intensity representations. Three-task parallel-input evaluations further establish the applicability of this strategy to simultaneous processing of multiple inputs. The results show that random-field ensemble training reduces multiplexed classification degradation caused by coherence mismatch, while revealing a trade-off between absolute accuracy and stability across coherence conditions.

\section{Results}
\subsection{Partially coherent OAM-multiplexed diffractive inference}\label{sec2}
\begin{figure}
  \centering
  \includegraphics[width=1\linewidth]{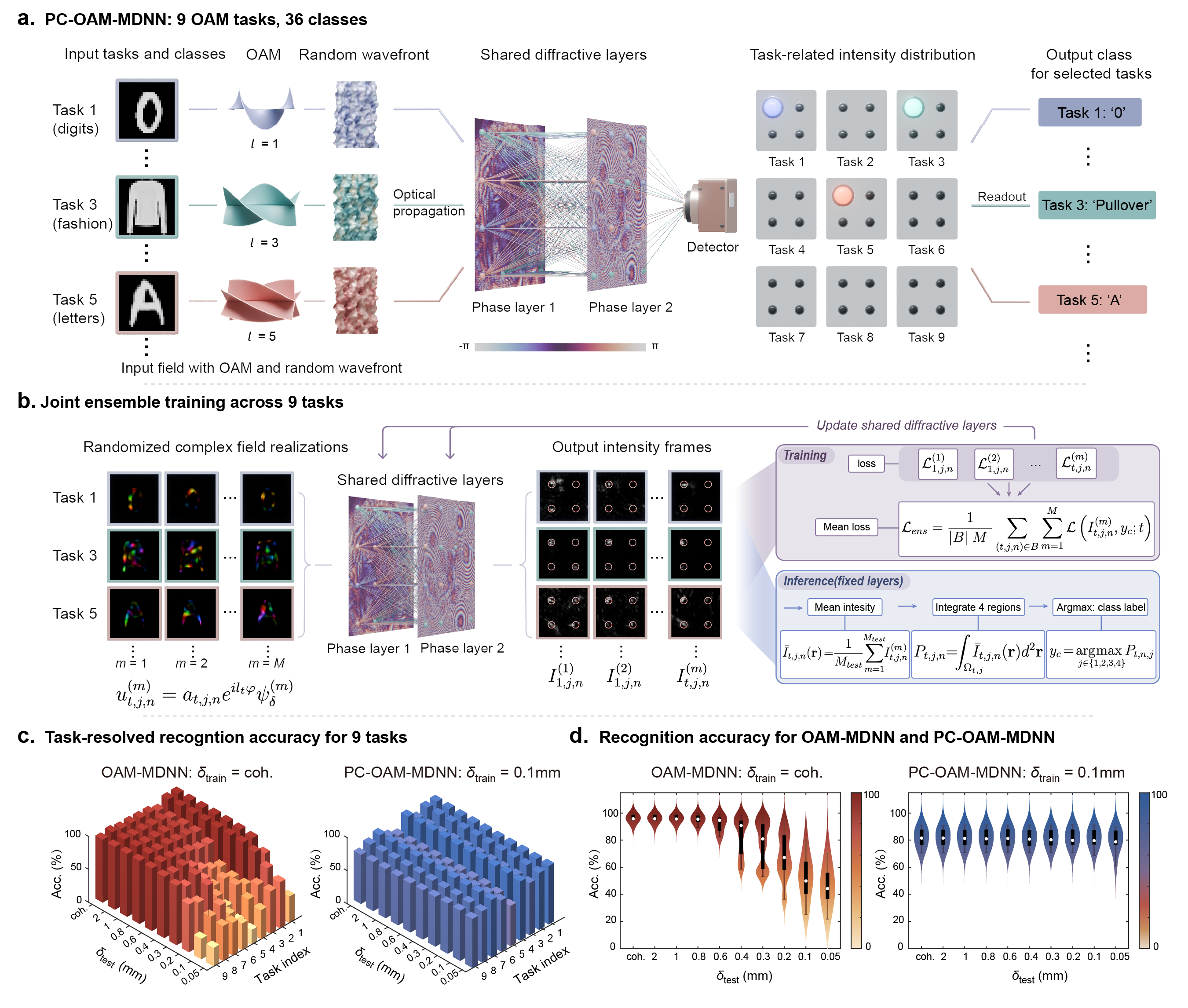}
  \caption{\textbf{Architecture and inference across spatial coherence conditions in PC-OAM-MDNN.} $\textbf{a}$, Nine four-class tasks, encoded by OAM charges $\left(\ell_t=1-9\right)$, share two phase-only diffractive layers. Classification uses the largest integrated intensity among the target task's four detection regions. \textbf{b}, Ensemble training averages classification losses evaluated separately for individual random-field realizations of each sample; inference averages output intensities with fixed phases before classification. \textbf{c},\textbf{d}, Task-resolved accuracies (\textbf{c}) and accuracy distributions across the nine tasks, shown as violin plots (\textbf{d}), for coherent training and training at 0.1 mm across test coherence lengths.}
  \label{fig1}
\end{figure}

Figure~\ref{fig1}a illustrates the PC-OAM-MDNN architecture and inference process. Nine tasks are labelled by distinct OAM topological charges, with four classes per task drawn from MNIST\cite{26}, Fashion-MNIST\cite{27} and EMNIST\cite{28} (36 classes in total; Supplementary Note 1). Under partially coherent illumination, an input image is combined with the OAM encoding of its task and propagates through two trainable phase-only diffractive layers. The detector plane contains nine task regions, each with four class-specific detection regions. Classification compares only the four integrated signals belonging to the selected task and assigns the class associated with the largest signal.
To distinguish image information, task encoding and spatial-coherence modulation, we write the $m$th input-field realization for sample $n$ of class $j$ in task $t$ as
\begin{equation}
u_{t,j,n}^{(m)}(\mathbf{r})=a_{t,j,n}(\mathbf{r})\mathrm{e}^{i\ell_{t}\varphi}\psi_{\delta}^{(m)}(\mathbf{r}).
\label{eq1}
\end{equation}
Here, $\mathbf{r}$ is the transverse coordinate, $a_{t,j,n}$ is the image amplitude encoding, $\ell_{t}$ is the task-specific topological charge, $\varphi$ is the azimuthal angle and $\psi_{\delta}^{(m)}$ is the $m$th random modulation field for spatial coherence length $\delta$. The product defines the complete input-field realization $u_{t,j,n}^{(m)}$. Varying the random modulation while retaining the image and task encoding generates an ensemble for the same input. The construction of the random fields is described in Supplementary Note 2\cite{29,30,31}.

Figure~\ref{fig1}b outlines joint ensemble training across the nine tasks. Let $\mathcal{H}_{\theta}$ denote the optical-field mapping of the two-layer network, $\theta$ the shared phase parameters, $\mathcal{B}$ the current update batch and $y_{c}$ the true class label. The training objective is
\begin{equation}
\mathcal{L}_{\mathrm{ens}}(\theta)=\frac{1}{|\mathcal{B}|M}\sum_{(t,j,n)\in\mathcal{B}}\sum_{m=1}^{M}\mathcal{L}\left(\left|\mathcal{H}_{\theta}\left[u_{t,j,n}^{(m)}\right]\right|^{2},y_{c};t\right).
\label{eq2}
\end{equation}
The loss $\mathcal{L}$ is evaluated within the corresponding task, and $M$ is the number of random realizations per sample. Equation~\eqref{eq2} first evaluates the loss from each realization's output intensity, then averages all realization-level losses in the batch to update the same phase parameters. Tasks and classes contribute equally to each update, so that class discrimination and random-field fluctuations jointly constrain the shared layers. Averaging losses across input realizations differs from combining predictions from independently trained diffractive networks\cite{32}.

Training uses 2000 samples per class and 20 random-field realizations per sample. Each update jointly incorporates all nine tasks and their constituent classes, and training completes a single pass through the dataset. Sampling, propagation and optimization details are provided in Methods and Supplementary Note 3.

During inference, the trained phase parameters $\theta$ are fixed. Realizations generated under the test coherence condition propagate independently, and their output intensities are averaged before integrating over the four task-specific detection regions
\begin{equation}
\begin{aligned}
&\bar{I}_{t,j,n}(\mathbf{r})=\frac{1}{M_{\text{test}}}\sum_{m=1}^{M_{\text{test}}}
\left| \mathcal{H}_{\theta}\big[u_{t,j,n}^{(m)}\big](\mathbf{r}) \right|^2,\\
&P_{t,q,n}=\iint_{\Omega_{t,q}}\bar{I}_{t,j,n}(\mathbf{r})d^2\mathbf{r},
\qquad
j_c= \mathop{\arg\max}_{q\in\{1,2,3,4\}} P_{t,q,n}.
\end{aligned}
\label{eq3}
\end{equation}
Here, $M_{\text{test}}$ is the number of inference realizations, $\Omega_{t,q}$ is the detection region for candidate class $q$ in task $t$, and $P_{t,q,n}$ is its integrated signal. The candidate-class index $q$ distinguishes the readout regions from the input class $j$. Equation~\eqref{eq3} places intensity averaging before classification readout, whereas equation~\eqref{eq2} averages losses during training.

We first compare an OAM-MDNN trained under fully coherent illumination with a PC-OAM-MDNN trained at a coherence length of 0.1 mm. We denote the training and test spatial coherence lengths by $\delta_{\mathrm{train}}$ and $\delta_{\mathrm{test}}$ , respectively. The test set contains 200 samples per class, or 7200 samples in total. Class accuracy is the fraction of correctly classified samples within that class; task accuracy is the mean of its four class accuracies. Figure~\ref{fig1}c presents the accuracy of all nine tasks across test coherence lengths, with full values provided in Supplementary Note 4. Coherent training yields high accuracy under high-coherence illumination, but several tasks deteriorate substantially as the test coherence length decreases. Training at 0.1 mm produces more stable performance over the tested range and improves recognition at low coherence. The violin plots in Fig.~\ref{fig1}d summarize the nine task accuracies at each test condition. Their distributions shift towards lower values for the coherently trained network but change much less for the network trained at 0.1 mm. In d, white points indicate medians, thick black bars span the interquartile range, and thin black lines extend to the minimum and maximum task accuracies. Joint optimization over field statistics thus extends the range of illumination coherence over which the shared network supports multitask recognition.

\subsection{Training coherence and classification across coherence conditions}
\begin{figure}
  \centering
  \includegraphics[width=1\linewidth]{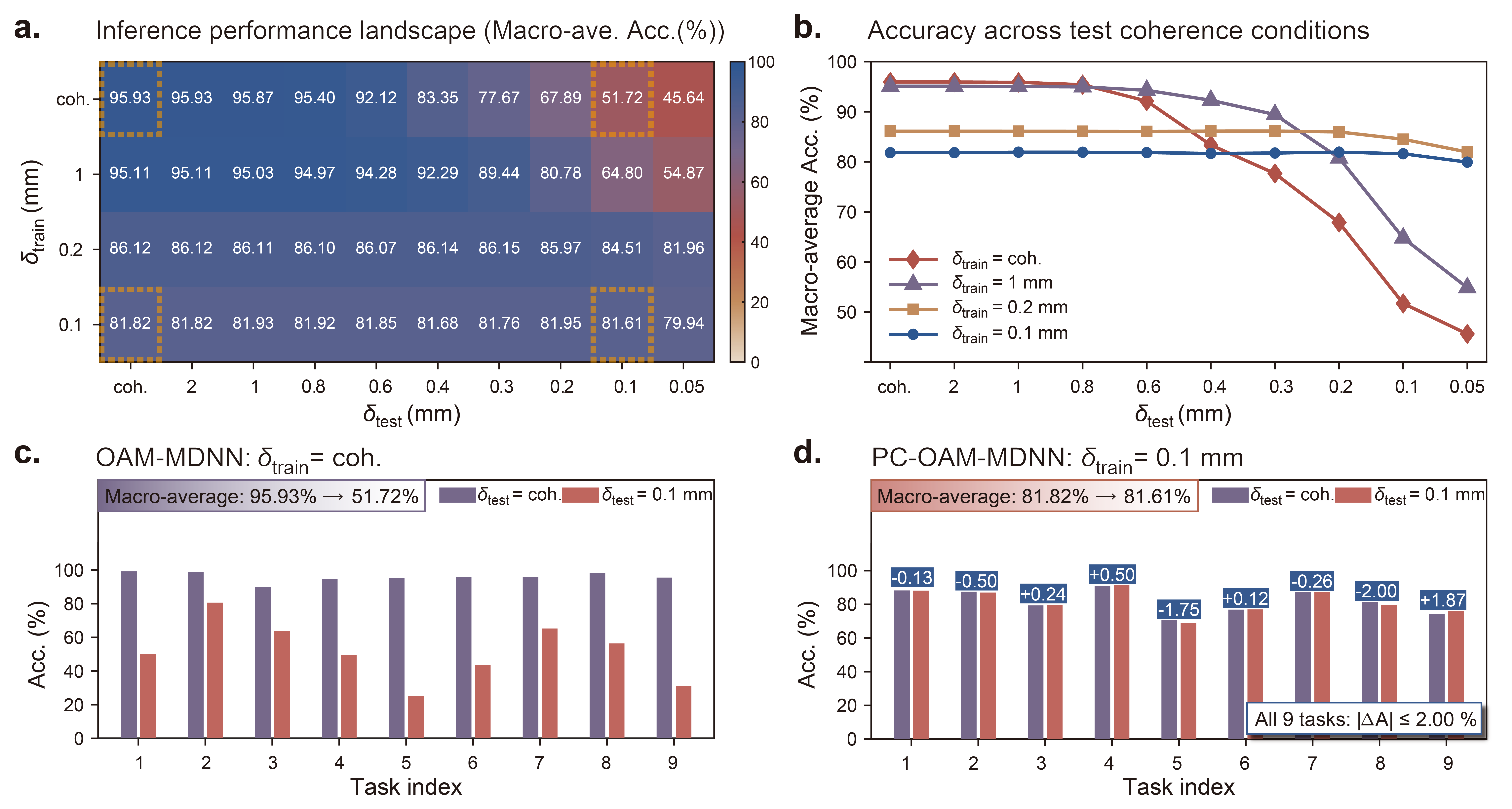}
  \caption{\textbf{Training coherence governs classification accuracy and stability.} \textbf{a},\textbf{b}, Macro-average accuracy over 36 classes across training and test coherence conditions, shown as a heatmap (\textbf{a}) and curves (\textbf{b}). Dashed boxes highlight the conditions compared in c,d. \textbf{c},\textbf{d}, Task accuracies under fully coherent and 0.1 mm testing after coherent training (\textbf{c}) or training at 0.1 mm (\textbf{d}). Labels in d indicate changes in percentage points; all nine tasks change by no more than 2 percentage points.}
  \label{fig2}
\end{figure}

We next examine how training coherence determines classification performance across test conditions. Four networks are trained under fully coherent illumination or partially coherent illumination with coherence lengths of 1, 0.2 and 0.1 mm. All networks contain the same nine tasks and 36 classes and use the training and test sets described above. Unless stated otherwise, overall accuracy denotes the macro-average of the 36 class accuracies. Figure~\ref{fig2}a maps performance across training and test coherence lengths, and Fig.~\ref{fig2}b shows the corresponding curves.

The coherently trained network achieves an overall accuracy of 95.93\% under fully coherent testing, but its performance deteriorates as the test coherence length decreases. Accuracy falls to 51.72\% at 0.1 mm, a decrease of 44.21 percentage points, and to 45.64\% at 0.05 mm. Training at 1 mm yields 95.11\% accuracy under fully coherent testing and improves performance at low coherence relative to coherent training. Nevertheless, accuracy falls to 64.80\% and 54.87\% at test coherence lengths of 0.1 and 0.05 mm, respectively. Training with relatively high-coherence partially coherent fields therefore remains susceptible to illumination mismatch under the conditions examined here.

By contrast, the network trained at 0.1 mm maintains an overall accuracy above 80\% across the tested conditions from fully coherent illumination to 0.1 mm. Its accuracy changes from 81.82\% to 81.61\% between these endpoints, a decrease of only 0.21 percentage points. At 0.1 mm, it exceeds the coherently trained network by 29.89 percentage points. At 0.05 mm, its accuracy decreases to 79.94\%, but remains 34.30 percentage points above the coherent-training baseline. Ensemble training at a single partially coherent condition therefore supports inference across a broad range of test coherence lengths without readjusting the diffractive phases for each illumination condition.

Training coherence also introduces a trade-off between absolute accuracy and stability across coherence conditions. The network trained at 0.2 mm outperforms the network trained at 0.1 mm at every tested condition, achieving 86.12\%, 84.51\% and 81.96\% accuracy under fully coherent, 0.1 mm and 0.05 mm testing, respectively. However, its accuracy decreases by 1.61 percentage points between fully coherent and 0.1 mm testing, compared with 0.21 percentage points for the network trained at 0.1 mm. The former thus offers higher accuracy, whereas the latter varies less between these two conditions. Training coherence should consequently be chosen according to the anticipated illumination range and acceptable performance variation.

Figures~\ref{fig2}c and d compare the individual task accuracies under fully coherent and 0.1 mm testing. All nine tasks deteriorate after coherent training, with the lowest task accuracy reaching 25.25\%, showing that coherence mismatch affects more than a few isolated tasks. For training at 0.1 mm, the absolute accuracy change remains within 2 percentage points for every task. The stable overall accuracy therefore reflects stability at the task level rather than cancellation between improvements and losses across different tasks.

\subsection{Detector readout and experimental classification}
\begin{figure}
  \centering
  \includegraphics[width=1\linewidth]{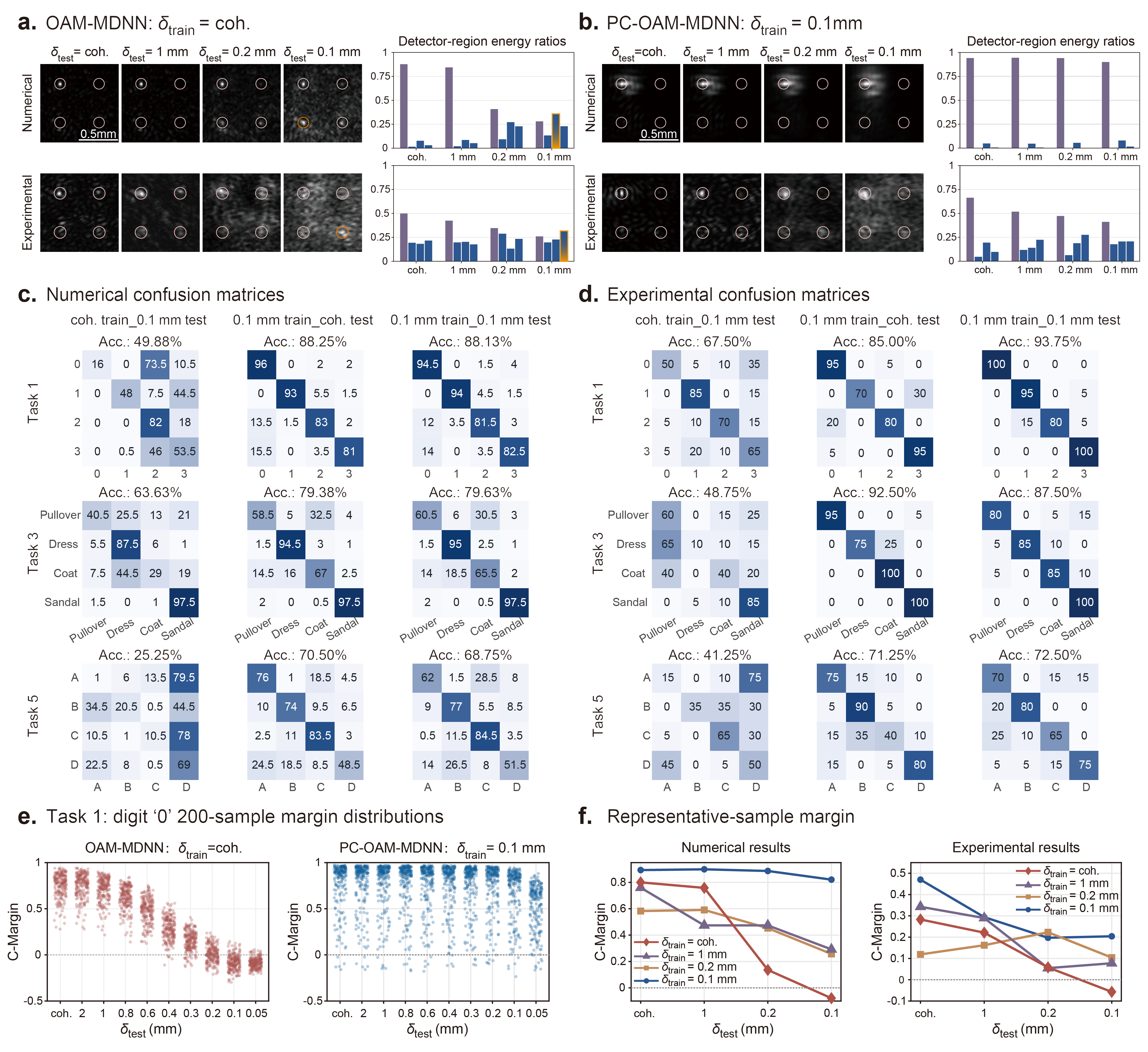}
  \caption{\textbf{Numerical and experimental validation of detector readout and classification stability across coherence conditions.} \textbf{a},\textbf{b}, Mean detector-plane intensities and detector-region energy ratios for digit ‘0’ after coherent training (\textbf{a}) or training at 0.1 mm (\textbf{b}). Upper and lower rows show numerical and experimental results. Circles mark detection regions; orange outlines indicate misclassification. \textbf{c},\textbf{d}, Row-normalized numerical (\textbf{c}) and experimental (\textbf{d}) confusion matrices for Tasks 1, 3 and 5, using 200 and 20 samples per class, respectively. \textbf{e}, Numerical margin distributions for 200 digit ‘0’ samples. \textbf{f}, Numerical and experimental margins for a representative sample under four training conditions. Negative margins indicate misclassification.}
  \label{fig3}
\end{figure}

We implement an optical system based on spatial light modulators (SLMs) to test the classification stability produced by random-field ensemble training (Supplementary Note 5). SLM1 generates random input fields carrying image information and task-specific OAM encoding. SLM2 displays the two trained diffractive phase profiles, and a charge-coupled device (CCD) camera records the output intensity. The random-field sequence on SLM1 is changed to vary the test spatial coherence length while both diffractive phase profiles remain fixed. Classification uses the four task-specific integrated signals obtained from the averaged output intensity. We examine mean detector-plane intensities, integrated signals, confusion matrices and classification margins. Figures~\ref{fig3}a and b show numerical and experimental results for a digit ‘0’ input from Task 1, using coherent training and training at 0.1 mm, respectively. Outputs for the other training conditions are provided in Supplementary Note 6.

For the coherently trained network, the correct-class signal dominates under fully coherent and relatively high-coherence testing. As the test coherence length decreases, competing signals increase; at 0.1 mm, the largest integrated signal shifts to an incorrect-class region in both the numerical and experimental results (Fig.~\ref{fig3}a). The network trained at 0.1 mm retains the largest signal in the correct-class region under all four conditions shown (Fig.~\ref{fig3}b). Although illumination coherence still changes the intensity pattern and energy distribution, the predicted class remains unchanged.

Figures~\ref{fig3}c and d extend this single-sample comparison to multiclass evaluation, presenting numerical and experimental confusion matrices for Tasks 1, 3 and 5, which cover digits, fashion items and letters, respectively. Matrices are normalized row-wise by the true class. Numerical and experimental evaluations use 200 and 20 samples per class, respectively; raw counts are provided in Supplementary Note 7. Coherent training followed by testing at 0.1 mm produces substantial off-diagonal populations for several classes, indicating a change in the class mapping under coherence mismatch. For example, 79.5\% of the numerical letter A samples in Task 5 are misclassified as D. Training at 0.1 mm improves this task’s numerical and experimental accuracies by 43.50 and 31.25 percentage points relative to their respective coherent-training baselines under the same test illumination, while retaining recognition under fully coherent testing. These comparisons concern the training strategies within each evaluation; numerical and experimental absolute accuracies should be interpreted in light of their different sample sizes. Both evaluations support the same improvement trend. Results for all tasks and training-test combinations are provided in Supplementary Note 8.

Figure~\ref{fig3}e shows the classification-margin distributions of 200 digit ‘0’ samples across test coherence lengths. We normalize the four integrated signals of a task by their sum to obtain $p_j$ and define the margin as $m=p_c-\max_{j\neq c}p_j$, where $c$ is the true class and the maximum is taken over the other three classes. A positive margin indicates correct classification, a negative margin indicates misclassification and zero denotes a tie involving the correct-class signal. Decreasing test coherence shifts the coherently trained network's margin distribution downwards and increases the number of negative-margin samples. The network trained at 0.1 mm retains more samples with large positive margins across a wider range of test conditions, indicating reduced loss of the correct-class signal advantage. Distributions for the remaining classes and training conditions are presented in Supplementary Note 9.

The representative-sample curves in Fig.~\ref{fig3}f are consistent with these population distributions. Both numerical and experimental margins become negative at 0.1 mm for the coherently trained network, whereas the networks trained under partially coherent illumination retain positive margins under the conditions shown. Although the experimental margin of the network trained at 0.1 mm decreases at low coherence, the predicted class remains unchanged. These single-class statistics reveal how the signal advantage changes with coherence; overall recognition performance is established by the multiclass evaluations, which also show that improved illumination tolerance does not eliminate differences in task difficulty.

\subsection{Interlayer optical-field representations and classification stability}
\begin{figure}
  \centering
  \includegraphics[width=1\linewidth]{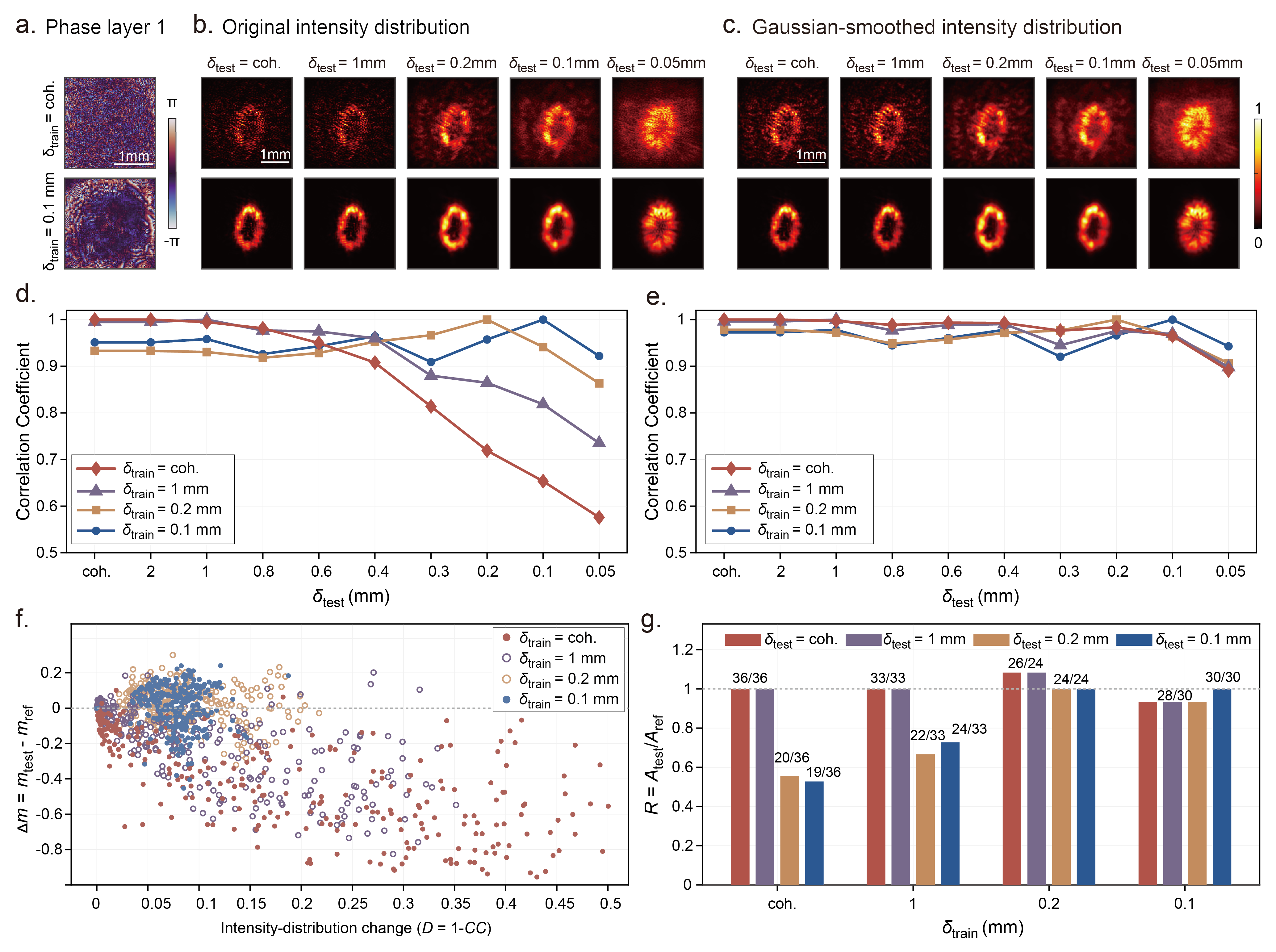}
  \caption{\textbf{Interlayer intensity preservation and its relationship to classification stability.} \textbf{a}, First-layer phase profiles after coherent training or training at 0.1 mm. \textbf{b},\textbf{c}, Original (\textbf{b}) and Gaussian-smoothed (\textbf{c}) interlayer intensities for digit ‘0’, averaged over 20 realizations. \textbf{d},\textbf{e}, Pearson correlation coefficients of the original intensity (\textbf{d}) and Gaussian-smoothed intensity (\textbf{e}) of each network at different test coherence conditions. \textbf{f}, Margin change, $\Delta m=m_{\mathrm{test}}-m_{\mathrm{ref}}$, versus intensity-distribution change, $D=1-CC$, for one sample per class across ten test conditions. \textbf{g}, Relative accuracy, $R=A_{\mathrm{test}}/A_{\mathrm{ref}}$, for the same 36 samples.}
  \label{fig4}
\end{figure}

To examine how classification stability manifests inside the network, we analyse the mean intensity after propagation over 100 mm from the first diffractive layer to the plane immediately before the second layer. Figure~\ref{fig4}a shows the first-layer phase profiles after coherent training and training at 0.1 mm. Figure~\ref{fig4}b shows the interlayer intensities for the same digit ‘0’ input across test coherence lengths. Each intensity image is averaged over 20 random realizations. The coherently trained network exhibits rich interference texture at high coherence, but local bright features and energy distributions change substantially at low coherence. Networks trained at low coherence retain more similar spatial distributions, indicating reduced sensitivity of their interlayer intensity representations to illumination coherence. Figure~\ref{fig4}c shows the corresponding Gaussian-smoothed intensities to aid visualization of the principal spatial structures (the processing method is described in Supplementary Note 10). Smoothing is used only for field analysis; it is not an additional network layer and does not alter classification readout. Figure~\ref{fig4}d and e compare correlation coefficients for the original and Gaussian-smoothed intensities. Each network uses the intensity of the same input at matching training and test coherence lengths as its reference, so the curves measure preservation relative to each network's own reference state. Results for all classes are provided in Supplementary Note 11. Original-intensity similarity decreases markedly at low test coherence for coherent training, with a similar trend after training at 1 mm. Training at 0.2 or 0.1 mm maintains higher similarity over a wider range. Correlation coefficients are generally higher after Gaussian smoothing, indicating that the principal spatial structures are more stable than local texture and intensity redistribution.

Figure~\ref{fig4}f pairs changes in interlayer intensity and output margin for individual samples across test coherence conditions. The horizontal axis is the structural change $D=1-CC$, where $CC$ is the correlation coefficient between the original interlayer intensity and its reference. The vertical axis is the margin change $\Delta m=m_{\text{test}}-m_{\text{ref}}$, using the same reference conditions as Fig.~\ref{fig4}d. A larger $D$ indicates greater departure from the reference intensity, while a negative $\Delta m$ indicates a weaker correct-class signal relative to its strongest competitor. The coherently trained network exhibits many samples with substantial margin reductions across a broad range of structural changes; training at 1 mm shows a similar pattern. Results for training at 0.1 and 0.2 mm are concentrated at smaller structural changes, with margin changes closer to zero. However, the classification outcome depends on the sign of $m_{\text{test}}=m_{\text{ref}}+\Delta m$. A margin decrease alone does not establish misclassification, and samples near the decision boundary can be misclassified after even a small change.

Figure~\ref{fig4}g therefore reports the corresponding classification outcomes for a subset containing one sample from each of the 36 classes. We calculate accuracy as $A=N_c/36$, where $N_c$ is the number classified correctly, and relative accuracy as $R=A_{\mathrm{test}}/A_{\mathrm{ref}}$. The reference again uses a test coherence length equal to the training coherence length. Bar heights show relative accuracy, with annotations reporting the correct-count comparison. The coherently trained network correctly classifies all 36 samples under its fully coherent reference condition, but only 20 and 19 samples at test coherence lengths of 0.2 and 0.1 mm, respectively. The decrease in margin is thus accompanied by more misclassifications. The network trained at 0.1 mm correctly classifies 30 samples at its reference condition and 28 under fully coherent, 1 mm and 0.2 mm testing. This smaller variation in correct counts is consistent with the smaller structural and margin changes in Fig.~\ref{fig4}f. Relative accuracy can exceed one: the network trained at 0.2 mm correctly classifies 26 samples under fully coherent testing, compared with 24 at its reference condition, giving $R=26/24$. This quantity is an accuracy ratio relative to the reference condition, not a conditional probability of retaining samples that were initially classified correctly.

These observations are consistent with the role of spatial coherence in diffractive interference. Phase modulation and propagation determine the superposition of fields from different positions, while input spatial coherence controls the contribution of cross terms to the mean intensity. Coherent training may produce mappings sensitive to particular interference relationships. Ensemble training instead requires the shared parameters to reduce the loss across multiple random inputs, which can reduce dependence on instantaneous interference details. Interlayer intensity does not capture all phase and spatial-coherence information, so high intensity similarity is not sufficient for correct classification; it must be interpreted alongside margins and actual decisions.

\subsection{Three-task parallel optical inference}
Following the evaluation of nine tasks with inputs presented one task at a time, we numerically examine simultaneous three-task inference using a separately trained shared diffractive network. The selected tasks—Tasks 1, 4 and 7—comprise digits 0, 1, 2 and 3; the fashion classes Shirt, Sneaker, Bag and Boot; and letters I, J, K and M, respectively, giving 12 classes in total. Each parallel input contains one sample from each task, and the three OAM-encoded fields jointly propagate through the two shared diffractive layers. Three rows of detection regions correspond to digits, fashion items and letters, respectively, with four class regions per row. Networks are trained under fully coherent illumination or at a coherence length of 0.1 mm. During testing, their parameters remain fixed, and the three tasks are read independently from the averaged output intensity.

\begin{figure}
  \centering
  \includegraphics[width=1\linewidth]{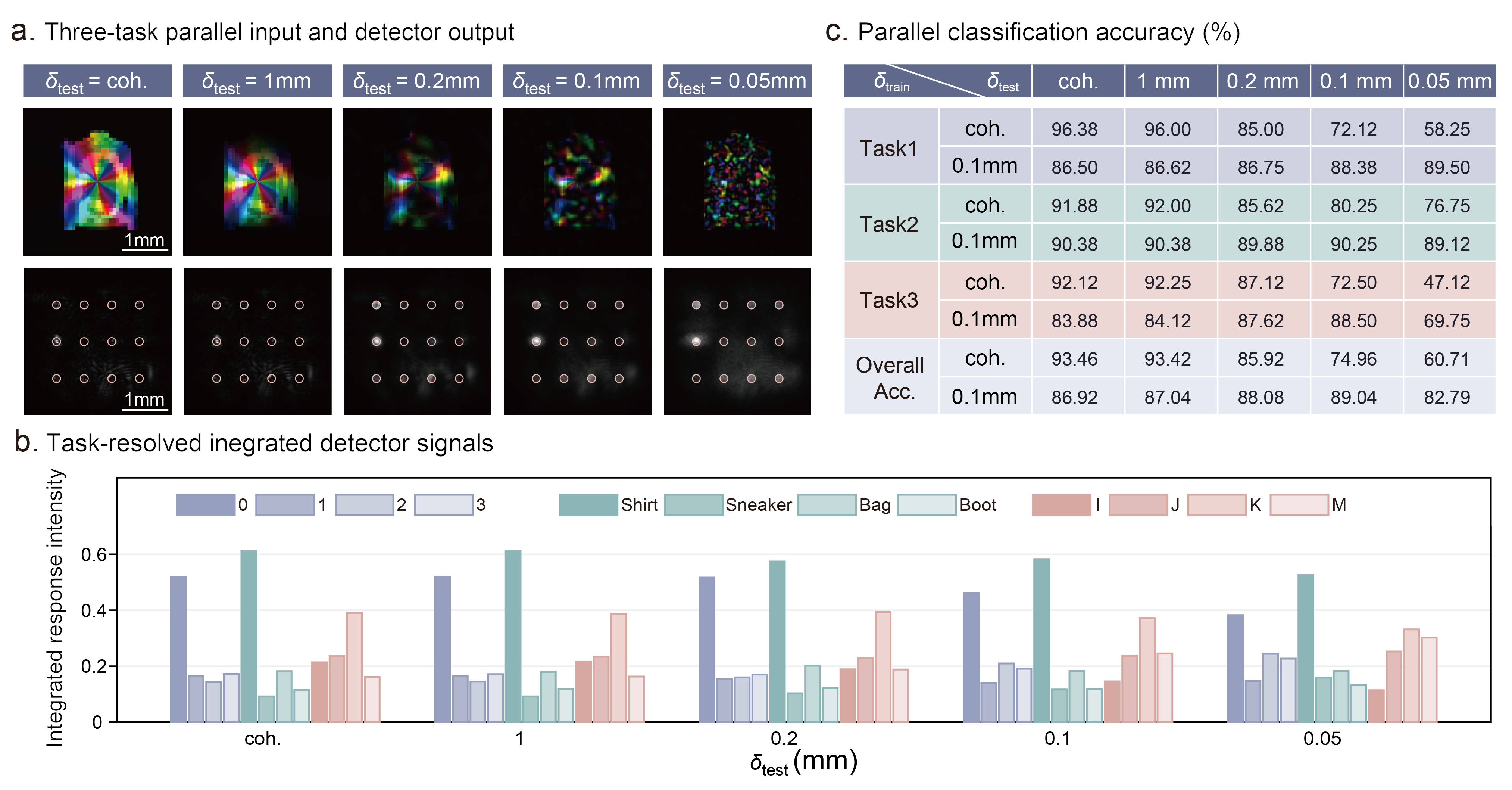}
  \caption{\textbf{Three-task parallel optical inference under varying spatial coherence.} \textbf{a}, Joint amplitude-phase representations of parallel inputs comprising digit ‘0’, Shirt and letter ‘K’ (top), and mean output intensities from the network trained at 0.1 mm (bottom). Detector rows correspond to the three tasks, with four class regions per task. \textbf{b}, Corresponding integrated detector signals. \textbf{c}, Task-resolved and overall accuracies after coherent training or training at 0.1 mm. Overall accuracy is the mean of the three task accuracies. Both networks are trained for the three-task parallel configuration.}
  \label{fig5}
\end{figure}

Figures~\ref{fig5}a and b present one fixed triplet comprising digit ‘0’, Shirt and letter ‘K’ across the test illumination conditions, showing an input-field realization, the mean output intensity and the integrated detector signals. As the test coherence length decreases, random amplitude and phase fluctuations become more pronounced and the output energy distribution changes. Nevertheless, the correct-class signal remains the largest for all three tasks in this selected example. The example illustrates parallel readout across coherence conditions after partially coherent training; population-level performance is assessed by the complete test statistics in Fig.~\ref{fig5}c.

Figure~\ref{fig5}c summarizes individual-task and overall accuracies for both training conditions. The coherently trained network achieves a mean accuracy of 93.46\% under fully coherent testing, decreasing to 60.71\% at test coherence lengths of 0.05 mm. Its maximum-to-minimum accuracy range is 32.75 percentage points across the tested conditions, and individual-task results show that degradation affects several concurrent inputs. Training at 0.1 mm reduces the overall accuracy range to 6.25 percentage points over the same test conditions. At 0.1 and 0.05 mm, it outperforms coherent training by 14.08 and 22.08 percentage points, respectively, combining greater stability with improved low-coherence accuracy. Task sensitivities nevertheless differ. At 0.05 mm, digit and fashion accuracies remain at 89.50\% and 89.12\%, whereas letter accuracy decreases to 69.75\% and accounts for most of the mean-accuracy reduction. The selected successful triplet therefore does not represent every input. This dedicated three-task network establishes the applicability of ensemble optimization to parallel inference while revealing different coherence tolerances among tasks.

\section{Discussion}
We have introduced and experimentally demonstrated a PC-OAM-MDNN that incorporates input spatial-coherence statistics into joint optimization of shared phase-only layers. Evaluations of nine tasks and 36 classes, together with numerical and experimental detector readouts, confusion matrices and classification margins, show reduced recognition degradation under coherence mismatch. Three-task parallel inference extends this approach to simultaneous inputs, demonstrating that task multiplexing and classification stability across coherence conditions can be supported within a shared diffractive architecture.

Interlayer-field analysis shows that networks trained under partially coherent illumination better preserve their mean intensity distributions relative to their own reference states under changing illumination, alongside smaller margin changes and more stable correct-classification counts. These observations support the interpretation that adaptation to multiple random-field realizations reduces dependence on particular interference details, although intensity similarity alone does not ensure correct classification. Lower training coherence is not universally preferable: its selection must balance absolute accuracy, performance variation and task-dependent coherence tolerance. Scaling parallel inference will require quantifying interchannel crosstalk and relative-power effects, as well as the dependence of recognition performance on the number of random realizations. The present validation is restricted to the spatial-coherence model and range tested here; applicability to other correlation structures or perturbations remains to be established. Together, these results provide an experimental basis for incorporating illumination statistics and task encoding into the design of multitask diffractive optical inference systems.

\backmatter

\section*{Methods}
\textbf{Datasets and task encoding.} Nine four-class tasks were constructed from eight MNIST digit classes, eight Fashion-MNIST classes and twenty EMNIST letter classes. Their assignments are listed in Supplementary Note 1. Each class contributed 2000 training samples and 200 independent test samples, giving 72000 training samples and 7200 test samples. The task-specific OAM topological charges were $\ell_t=1-9$; all four classes within a task shared the same charge. The image amplitude carried the class information, whereas the vortex phase labelled the task. Each input image was represented on a $280\times280$ grid with a sampling pitch of 8 $\mu\mathrm{m}$, corresponding to a physical size of $2.24\times2.24$ $\mathrm{mm}^2$ at the first diffractive layer. 

\textbf{Partially coherent input fields.} Input fields were constructed according to equation (1). For each sample, its image amplitude and task-specific vortex phase were held fixed while random complex modulation fields were generated with prescribed second-order statistics. The normalized spatial correlation was $\mu\left(\mathbf{r}_1,\mathbf{r}_2\right)=\exp[-|\mathbf{r}_2-\mathbf{r}_1|^2/\left(2\delta^2\right)]$, where $\delta$ denotes the spatial coherence length. Spatial-spectrum weighting of complex Gaussian noise produced the realizations, as detailed in Supplementary Note 2. Changing $\delta$ changed the spatial correlation while preserving the ensemble-mean input image intensity.

Networks were trained under fully coherent illumination or at $\delta_{\mathrm{train}}$ = 1, 0.2 or 0.1 mm. Numerical testing used fully coherent illumination and $\delta_{\mathrm{test}}$ = 2, 1, 0.8, 0.6, 0.4, 0.3, 0.2, 0.1 and 0.05 mm. The same test images were evaluated across coherence conditions with the trained phases fixed. 

\textbf{Diffractive propagation and ensemble optimization.} The network comprised two shared phase-only diffractive layers, each containing $400\times400$ trainable pixels with a sampling pitch of 8 $\mu\mathrm{m}$. Free-space propagation was calculated using the angular-spectrum method at a wavelength of 632.8 nm. The propagation distances between the two diffractive layers and from the second layer to the detector were 100 and 150 mm, respectively. The input field was relayed onto the first diffractive layer by a $4f$ imaging system.

For each realization, detector intensities were integrated over the four class-specific regions of the current task. A softmax was applied to these four responses, and cross-entropy was calculated against the true class. The ensemble objective in equation (2) averaged the realization-level losses before differentiation; intensities were not averaged before calculating the training loss. One update comprised four sampling rounds, each containing one sample from every task. The four rounds covered all four classes in each task, yielding 36 input samples and 720 realizations per update, with 20 realizations per sample. Adam updated both phase profiles jointly from the averaged loss. Each original training sample contributed to one update; 2000 updates completed one pass through the training set. Both diffractive phase profiles were initialized uniformly to zero and jointly optimized using Adam with a learning rate of 0.003, $\beta_1=0.9$, $\beta_2=0.999$ and $\varepsilon=10^{-8}$. The forward model, loss and optimizer equations are given in Supplementary Note 3.

\textbf{Optical implementation and intensity readout.} The experimental arrangement is shown in Supplementary Fig. S2. The laser beam passed through a neutral-density filter, beam expander and linear polarizer before a beam splitter directed it onto SLM1. Sequentially displayed computer-generated holograms encoded the input image, task-specific OAM and random modulation. A $4f$ system, with spatial filtering at its Fourier plane, relayed the modulated field to the first trained phase profile on SLM2. A folding mirror redirected the field to a separate region of the same SLM displaying the second phase profile. The optical path between these regions was 100 mm. A CCD camera recorded the output intensity of each realization.

Recorded intensities were averaged across realizations, and the resulting mean image was integrated over the four detection regions assigned to the selected task. The class with the largest integrated signal was predicted, as in equation~\eqref{eq3}. Only the random-field sequence and its statistics on SLM1 were changed between test coherence conditions; both trained phase profiles on SLM2 remained fixed. Experimental confusion matrices used 20 samples per class, compared with 200 per class in numerical evaluations.

\textbf{Computing platform.} Numerical simulations and network training were performed using Python 3.11.7 and PyTorch 2.1.2 on a workstation equipped with an NVIDIA GeForce RTX 4090 GPU, an Intel Core i7-13700KF processor and 64 GB of RAM, running 64-bit Windows 11.

\bmhead{Data availability}
All data are available in the main text and Supplementary Information. The datasets used in this study are publicly available and are cited in the references.

\bmhead{Code availability}
The codes that support the findings of this study are available on reasonable request from the corresponding authors.

\bmhead{Funding statement}
This work was funded by the National Natural Science Foundation of China (12374276, 12674366, 12534014, 12474333, 12604451, W2441005); Natural Science Foundation of Shandong Province (ZR2026QB27, ZR2025ZD21, ZR2026MS0048).

\bmhead{Author contributions}
J.Y., Y.S. and Y.C. conceived the project. Y.L. and X.Z. designed the optical setup, performed the simulations and analysed the data. S.L. and J.W. assisted with the experiment. Y.L. and X.P. analysed the data and prepared the manuscript. J.Y. and Y.C. supervised the research. All authors contributed to the manuscript writing.

\bmhead{Competing interests}
The authors declare no competing interests.

\bmhead{Additional information}
Supplementary information is available for this paper.
\end{document}